\documentclass[9pt,conference]{IEEEtran}
\IEEEoverridecommandlockouts

\def\BibTeX{{\rm B\kern-.05em{\sc i\kern-.025em b}\kern-.08em
    T\kern-.1667em\lower.7ex\hbox{E}\kern-.125emX}}

\AtBeginDocument{%
  \providecommand\BibTeX{{%
    Bib\TeX}}}

\usepackage[utf8]{inputenc} %
\usepackage[T1]{fontenc}    %
\usepackage{pifont}
\usepackage[normalem]{ulem}
\usepackage{xcolor} 
\usepackage{pifont} 
\usepackage{array}
\usepackage{soul}
\usepackage[colorlinks,
    linkcolor=red,citecolor=citecolor,urlcolor=blue]{hyperref}       %

\usepackage{algorithm}
\usepackage{graphicx}
\usepackage{threeparttable}
\usepackage{multirow}
\usepackage{amsmath}
\usepackage{bm}
\usepackage{bbm}
\usepackage{amsthm}
\usepackage{cite}
\usepackage{algpseudocode}
\usepackage{enumitem} %
\usepackage[subrefformat=parens,labelformat=parens]{subfig}

\usepackage{wrapfig}
\usepackage{xspace}

\definecolor{citecolor}{RGB}{34,139,34}
\definecolor{mydarkblue}{rgb}{0,0.08,1}
\definecolor{mydarkgreen}{rgb}{0.02,0.6,0.02}
\definecolor{mydarkred}{rgb}{0.8,0.02,0.02}
\definecolor{mydarkorange}{rgb}{0.40,0.2,0.02}
\definecolor{mypurple}{RGB}{111,0,255}
\definecolor{myred}{rgb}{1.0,0.0,0.0}
\definecolor{mygold}{rgb}{0.75,0.6,0.12}
\definecolor{myblue}{rgb}{0,0.2,0.8}
\definecolor{mydarkgray}{rgb}{0.,0.2,0.2}

\definecolor{lightred}{RGB}{255,235,235}
\definecolor{lightgreen}{RGB}{235,255,235}
\definecolor{lightblue}{RGB}{235,235,255}
\definecolor{lightcyan}{RGB}{235,255,255}
\definecolor{lightmagenta}{RGB}{255,235,255}
\definecolor{lightyellow}{RGB}{255,255,235}

\definecolor{qxkcolor}{RGB}{215,235,255}
\definecolor{softmaxcolor}{RGB}{230,235,255}
\definecolor{probxvcolor}{RGB}{255,255,235}

\definecolor{topkcolor}{RGB}{255,235,235}
\definecolor{zecolor}{RGB}{255,255,235}
\definecolor{dynacolor}{RGB}{235,255,255}

\definecolor{reviewcolor}{RGB}{0,0,200}

\theoremstyle{plain}

\theoremstyle{definition}

\algdef{SE}[DOWHILE]{Do}{doWhile}{\algorithmicdo}[1]{\algorithmicwhile\ #1}%

\newcommand{\squishlist}{
 \begin{list}{$\bullet$}
  { \setlength{\itemsep}{0pt}
     \setlength{\parsep}{3pt}
     \setlength{\topsep}{3pt}
     \setlength{\partopsep}{0pt}
     \setlength{\leftmargin}{1.5em}
     \setlength{\labelwidth}{1em}
     \setlength{\labelsep}{0.5em} } }
     
\newcommand{\squishend}{
  \end{list}  }

\newcommand{\titlename}{\texttt{LightWeave}\xspace}

\providecommand{\LWArch}{\titlename-\textsc{Arch}\xspace}
\providecommand{\LWLink}{\titlename-\textsc{Link}\xspace}
\providecommand{\LWSim}{\titlename-\textsc{Sim}\xspace}
\providecommand{\LWOpt}{\titlename-\textsc{Opt}\xspace}

\graphicspath{{./figs/}}
\usepackage{geometry}
\usepackage{booktabs}
\usepackage{tabularx}

\begin{document}

\title{\titlename: A Unified Physics-to-Workload Infrastructure for Photonics-Empowered AI Systems at Scale
}

\author{
Ziang Yin\textsuperscript{1},
Shihao Song\textsuperscript{2},
Jeff Zhang\textsuperscript{1},
Jiaqi Gu\textsuperscript{1,$\dagger$}\\
\textsuperscript{1}Arizona State University \quad
\textsuperscript{2}NVIDIA Corporation \\
\textsuperscript{$\dagger$}jiaqigu@asu.edu
}

\pagestyle{plain} %

\maketitle

\begin{abstract}
\label{abstract}
Photonic computing and optical interconnects offer a promising path to overcome the computing, communication, and energy bottlenecks of large-scale AI systems.
However, photonic technologies are largely optimized at the device or circuit level, while system studies often rely on idealized hardware abstractions, leaving a gap between physical capabilities and distributed workload performance.
We present \titlename, a unified physics-to-workload infrastructure that bridges this gap through hierarchical electronic-photonic system modeling, physics-grounded compute-communication analysis, and distributed AI execution.
By propagating device and circuit characteristics into system constraints, \titlename captures physical feasibility and technology-dependent performance while supporting scaling and cross-layer sensitivity analyses that expose system bottlenecks and their physical origins.
Validated against published hardware data of four photonic processors and two optical links and cross-checked against ASTRA-sim, \titlename supports mixture-of-experts and dense LLM inference at up to 1,024 packages.
A representative study using \titlename shows that a 40$\times$ faster photonic core design alone yields only 1.5-3.6$\times$ higher throughput and 1.1-1.4$\times$ higher tokens per joule, while coordinated technology and architectural choices achieve 6.3-10.3$\times$ and up to 2.7$\times$, respectively.
It further reveals that more aggressive photonic integration, from pluggable to 3D co-packaged optics, is not always the most efficient way of system scale-out.
\titlename serves as a foundational infrastructure bridging photonic physics, system architecture, and distributed AI workloads, enabling physics-grounded scaling analysis, bottleneck diagnosis, and technology exploration for future photonic AI systems.
We will open-source the code.

\end{abstract}

\section{Introduction}
\label{sec:Introduction}
Frontier AI is driving large-scale distributed computing, with growing demands on computation, memory, communication bandwidth, and efficiency~\cite{narayanan2021megatron,pope2023inference}.
Photonics offers promising solutions to these scaling challenges~\cite{NP_NaturePhotonics2021_Shastri}: optical I/O, near- and co-packaged optics, and heterogeneous integration enable high-bandwidth connectivity across chips, packages, and distributed systems~\cite{wade2020teraphy,ding2025photonicfabric,bernadskiy2025moe3d}, while photonic computing exploits optical parallelism for high-throughput, energy-efficient AI acceleration~\cite{NP_NATURE2017_Shen,NP_Nature2021_Feldmann,NP_HPCA2024_Zhu,zhang2026skylight,ahmed2025universal}.
With growing industrial and academic momentum, electronic-photonic integrated circuits (EPICs) are emerging as a key technology for next-generation AI infrastructure, with the potential to reshape how computing resources are interconnected and scaled.

Photonic devices and circuits are often optimized for bandwidth, loss, efficiency, and signal-to-noise ratio (SNR), while their system-level benefits are assessed under simplified assumptions of hardware utilization, workload balance, and communication cost.
\begin{figure}
    \centering
    \includegraphics[width=0.99\columnwidth]{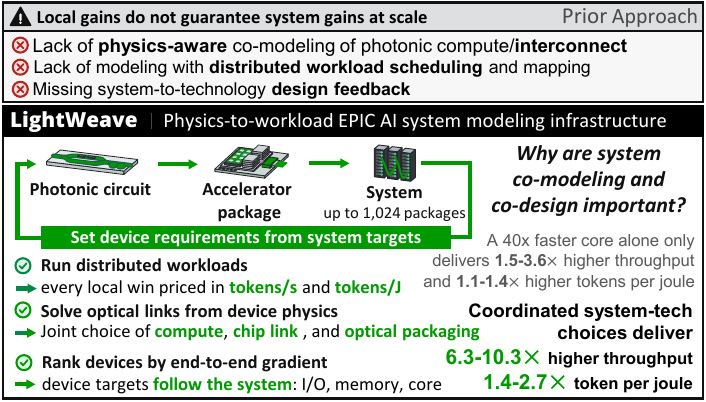}
    \caption{\titlename bridges photonic computing and optical interconnect modeling with distributed AI system simulation, enabling physics-grounded scaling analysis and technology exploration.
    }
    \label{fig:teaser}
    \vspace{-10pt}
\end{figure}

The value of a device-level improvement depends on the system bottleneck, which shifts with workload mapping, communication patterns, and scale.
Our study reveals this disconnect: a 40$\times$ faster photonic core yields only 1.5--3.6$\times$ higher system throughput and 1.1--1.4$\times$ higher efficiency as electronic processing, memory, and communication become the limiting factors (Fig.~\ref{fig:teaser}).
Conversely, system-level exploration often assumes idealized bandwidth and connectivity without accounting for the physical limits that govern realization.
Aggressive scaling of circuit size, symbol rate, or wavelength density can degrade optical power and noise margins, forcing lower data rates, stronger error correction, or changes in network organization that undermine the anticipated system-level gains.
These disconnects can misdirect technology development toward diminishing system-level returns and architectural exploration toward physically infeasible or inefficient designs.

On the photonics side, device and circuit optimization~\cite{molesky2018inverse,gu2022neurolight,gu2022adept,zhou2025lidar2} and electronic-photonic modeling~\cite{sun2012dsent,chan2010phoenixsim,andrulis2024photonic,yin2025simphony,lightsim2026} have advanced physical design and accelerator evaluation, but rarely address \ding{202}~distributed AI systems integrating photonic computing and optical interconnects.
On the systems side, AI simulators~\cite{won2023astrasim2,isaev2023calculon,reddi2026mlsysim} and photonic system studies~\cite{ding2025photonicfabric,bernadskiy2025moe3d,madhavan2026prefill,bai2026chiplight} prescribe hardware capabilities and abstract away \ding{203}~optical interconnect modeling analysis and \ding{204}~circuit-level physics that govern achievable performance.
Although existing tools model \ding{205}~workload imbalance~\cite{won2023astrasim2} and \ding{206}~network contention~\cite{won2023astrasim2,bai2026chiplight}, their coupling with photonic physics remains limited.
This gap prevents systematic evaluation of how physical capabilities translate into workload performance and \ding{207}~end-to-end sensitivity analysis that connects system bottlenecks to technology requirements (Table~\ref{tab:t1}).

We present \textbf{\titlename}, a unified physics-to-workload infrastructure integrating photonic computing, optical interconnects, and distributed AI execution.
Its hierarchical hardware representation propagates device physics into achievable compute and communication capabilities, while resource-aware workload scheduling captures how these capabilities translate into system performance.
Beyond forward evaluation, \titlename features analytical scaling models and end-to-end sensitivity analysis capabilities that expose system bottlenecks and guide technology and system co-evolution.

Our main contributions are as follows:
\begin{itemize}
    \item \textbf{A unified physics-to-system infrastructure}~\ding{202} establishes a hierarchical electronic-photonic modeling infrastructure that unifies computing architectures, optical interconnects, multi-package integration, and distributed AI workloads, enabling physics-grounded, end-to-end evaluation of EPIC AI systems.
    \item \textbf{Physics-grounded compute-communication modeling} incorporates photonic physics, optical interconnect modeling analysis~(\ding{203}), and circuit simulation~(\ding{204})~\cite{daunt2026circulax} to explore feasible system interconnects and reveal technology-dependent trade-offs that prior hardware abstractions cannot capture.
    \item \textbf{Predictive scaling analysis and technology pathfinding} use analytical models and end-to-end differentiable sensitivities~(\ding{207}) to uncover system bottlenecks and high-impact technology choices.
    \item \textbf{System scaling insights and design guidance} across five LLM inference workloads and up to 1,024 packages reveal how workload organization, optical interconnect, and integration choices reshape performance, energy efficiency, and scaling limits.
\end{itemize}

\begin{table}[t]
  \definecolor{mYes}{HTML}{1E8E5A}
  \definecolor{mPart}{HTML}{C98A00}
  \definecolor{mNo}{HTML}{C8372D}

  \providecommand{\cnum}[1]{\ding{\numexpr 201+#1\relax}}
  \providecommand{\cyes}{}
  \renewcommand{\cyes}{\textcolor{mYes}{\ding{51}}}
  \providecommand{\cpart}{}
  \renewcommand{\cpart}{\textcolor{mPart}{\ding{51}}}
  \providecommand{\cno}{}
  \renewcommand{\cno}{\textcolor{mNo}{\ding{55}}}

  \ifdefined\LWtablewidth\else
    \newlength{\LWtablewidth}
  \fi
  \setlength{\LWtablewidth}{506pt}

  \ifdefined\markw\else
    \newlength{\markw}
  \fi
  \setlength{\markw}{8pt}

  \providecommand{\tcell}{}
  \renewcommand{\tcell}[2]{%
    \hangindent=\markw\hangafter=1%
    \makebox[\markw][l]{#1}#2}

  \providecommand{\tyes}{}
  \renewcommand{\tyes}{%
    \centering\arraybackslash\cyes}

  \providecommand{\tno}{}
  \renewcommand{\tno}{%
    \centering\arraybackslash\cno}

  \providecommand{\tpart}{}
  \renewcommand{\tpart}[1]{%
    \tcell{\cpart}{#1}}

  \providecommand{\caphead}{}
  \renewcommand{\caphead}[2]{%
    \tcell{\cnum{#1}}{#2}}

  \providecommand{\grouprow}{}
  \renewcommand{\grouprow}[1]{%
    \multicolumn{7}{@{}l@{}}{%
      \makebox[\LWtablewidth][l]{%
        \itshape\color[gray]{0.35}%
        #1\hspace{5pt}%
        \leaders\hrule height 2.4pt depth -2pt\hfill}}}

  \caption{Physics-to-workload modeling capabilities of existing photonic AI system approaches (\cnum{1}--\cnum{6} in Fig.~\ref{fig:FrameworkOverview}; \cyes~yes, \cpart~partial, \cno~no).}
  \label{tab:t1}

  \centering
  \resizebox{\columnwidth}{!}{%
    \fontsize{8.5}{9.2}\selectfont
    \setlength{\tabcolsep}{0pt}%
    \renewcommand{\arraystretch}{1.0}%

    \begin{tabular}{@{}%
      >{\raggedright\arraybackslash
        \leftskip=3pt}p{95pt}%
      @{\hspace{4pt}}%
      >{\raggedright\arraybackslash}p{72pt}%
      @{\hspace{4pt}}%
      >{\raggedright\arraybackslash}p{81pt}%
      @{\hspace{4pt}}%
      >{\raggedright\arraybackslash}p{50pt}%
      @{\hspace{4pt}}%
      >{\raggedright\arraybackslash}p{60pt}%
      @{\hspace{4pt}}%
      >{\raggedright\arraybackslash}p{70pt}%
      @{\hspace{4pt}}%
      >{\raggedright\arraybackslash}p{54pt}%
      @{}}

      \toprule

      \leftskip=0pt\relax Tool / study
        & \caphead{1}{Device-to-system modeling}
        & \caphead{2}{Optical interconnect modeling analysis}
        & \caphead{3}{Circuit physics}
        & \caphead{4}{Workload imbalance}
        & \caphead{5}{Network\newline contention}
        & \caphead{6}{Cross-layer sensitivity} \\

      \addlinespace[-1pt]
      \grouprow{Cluster / system simulators}\\
      \addlinespace[-0.5pt]

      ASTRA-sim 2.0~\cite{won2023astrasim2}
        & \tno & \tno & \tno
        & \tpart{need trace} & \tyes & \tno \\

      Calculon~\cite{isaev2023calculon}
        & \tno & \tno & \tno
        & \tno & \tpart{analytical only} & \tno \\

      MLSys$\cdot$im~\cite{reddi2026mlsysim}
        & \tno & \tno & \tno
        & \tpart{analytical only}
        & \tpart{analytical only}
        & \tpart{numerical} \\

      CelestiSim~\cite{ding2025photonicfabric}
        & \tno & \tpart{energy/bit} & \tno
        & \tno & \tno & \tno \\

      \addlinespace[0.5pt]
      \grouprow{EPIC studies}\\
      \addlinespace[-0.5pt]

      Lightmatter MoE~\cite{bernadskiy2025moe3d}
        & \tpart{energy/bit scaling}
        & \tno & \tno & \tno
        & \tpart{analytical only} & \tno \\

      Madhavan et al.~\cite{madhavan2026prefill}
        & \tno & \tno & \tno & \tno
        & \tpart{request-level} & \tno \\

      ChipLight~\cite{bai2026chiplight}
        & \tpart{package-level}
        & \tpart{switch cost only}
        & \tno & \tno & \tyes & \tno \\

      \addlinespace[0.5pt]
      \grouprow{EPIC simulators}\\
      \addlinespace[-0.5pt]

      DSENT~\cite{sun2012dsent}
        & \tpart{chip level only}
        & \tyes & \tno & \tno
        & \tpart{on-chip only} & \tno \\

      PhoenixSim~\cite{chan2010phoenixsim}
        & \tpart{chip level only}
        & \tyes & \tno & \tno
        & \tpart{on-chip only} & \tno \\

      SimPhony~\cite{yin2025simphony}
        & \tpart{device to chip}
        & \tpart{core level only}
        & \tno & \tno & \tno & \tno \\

      LightSim~\cite{lightsim2026}
        & \tpart{device to chip}
        & \tpart{core level only}
        & \tno & \tno & \tno & \tno \\

      \midrule

      \leftskip=0pt\relax
      \textbf{This work}\newline
      \textit{\titlename}
        & \tcell{\cyes}{Device-to-cluster hierarchy}
        & \tcell{\cyes}{Physics-derived capacity}
        & \tcell{\cyes}{PIC solver integration}
        & \tcell{\cyes}{Workload scheduling}
        & \tcell{\cyes}{Analytical + simulation}
        & \tcell{\cyes}{Analytical autograd} \\

      \bottomrule
    \end{tabular}%
  }
  \vspace{-4pt}
\end{table}

We validate \titlename against published measurements and estimates for four representative photonic IC designs and two optical links and cross-check communication timing with ASTRA-sim~\cite{won2023astrasim2}.

\vspace{-5pt}

\section{Preliminary}
\label{sec:prelim}

\begin{figure}[t]
    \centering
    \includegraphics[width=0.95\columnwidth]{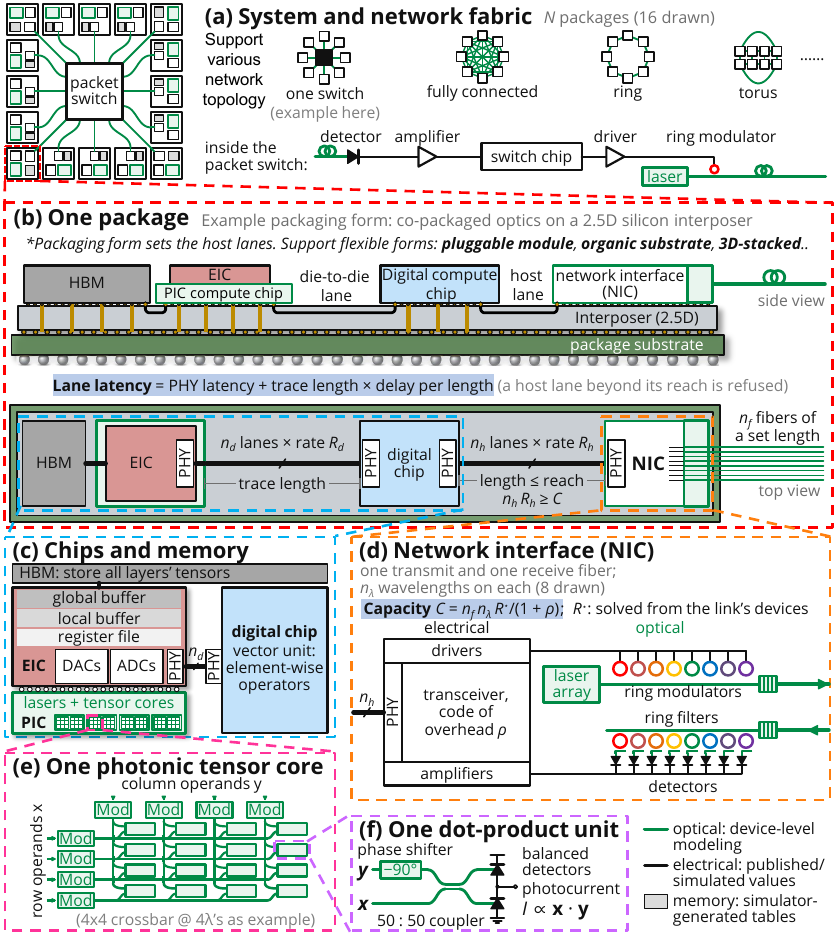}
    \caption{
    Hierarchical system modeling in \LWArch, from (a)~network fabric to (f)~photonic dot-product unit, illustrated with $N$ packages, a packet switch, 2.5D co-packaged optics, and a dynamic photonic tensor core~\cite{NP_HPCA2024_Zhu}. Device counts and packaging configurations are parameterized. EIC/PIC: electronic/photonic IC.
}
    \label{fig:system}
    \vspace{-10pt}
\end{figure}

\noindent\textbf{Anatomy of a Distributed EPIC AI System.}
Figure~\ref{fig:system} dissects a distributed EPIC AI system from the cluster down to a photonic device.
\uline{System~(a):} $N$ accelerator packages communicate over a configurable optical network, illustrated by a packet switch with optical-electrical-optical (OEO) conversion.
\uline{Package~(b):} pluggable optics, 2.5D interposers, or 3D stacking~\cite{seyedi2025cpo} integrate memory, compute chips, and network interfaces (NICs) through die-to-die links, reach-limited host lanes, and optical fibers.
\uline{Chips~(c):} the photonic chip (PIC) integrates lasers and tensor cores; the bonded electronic chip (EIC) handles conversion and three-level buffering below high-bandwidth memory (HBM); and the digital chip executes element-wise operations.
\uline{NIC~(d):} wavelength-division-multiplexed (WDM) links use ring modulators and filters~\cite{wade2020teraphy,rizzo2023kerr}, with per-wavelength rates constrained by optical power budgets, circuit response, and error correction.
\uline{Core~(e),\,(f):} photonic tensor cores (PTCs) perform stationary or dynamic matrix multiplication using optical dot-product arrays.
The illustrated dynamic PTC interferes modulated operands and detects their product via photodetection, supporting attention operation~\cite{NP_HPCA2024_Zhu,NP_JAP2024_Zhang}.

\noindent\textbf{Modeling Challenges.}
Three challenges arise in modeling distributed EPIC AI systems.
\uline{(i)~Depth:} the six-level hierarchy combines device physics, electronic hardware specifications, and memory models~\cite{li2020dramsim3}.
\uline{(ii)~Coupling:} hardware choices propagate across levels: the wavelength rate in~(d) determines the host-lane requirements in~(b), while their static power is charged over the workload step time determined by~(c).
\uline{(iii)~Workload:} modern AI workloads exhibit heterogeneous, sparse, irregular, and often imbalanced computation and communication patterns. For example, LLM prefill and decode phases~\cite{pope2023inference} employ distributed execution such as tensor parallelism (TP)~\cite{narayanan2021megatron} and expert parallelism (EP)~\cite{yang2025qwen3,deepseek2024v3,jiang2024mixtral}, making system performance dependent on workload mapping, scheduling, and communication contention~\cite{deepseek2025deepep}.

\noindent\textbf{Existing Simulation Tools.}
Existing tools fragment EPIC AI systems along critical boundaries.
EPIC simulators model devices but stop at on-chip networks~\cite{sun2012dsent,chan2010phoenixsim} or single accelerators~\cite{andrulis2024photonic,yin2025simphony,lightsim2026}; cluster simulators capture distributed execution by GPU traces~\cite{won2023astrasim2} or analytical abstractions~\cite{isaev2023calculon,reddi2026mlsysim}; and photonic system studies often assume declared energy per bit~\cite{ding2025photonicfabric,bernadskiy2025moe3d}.
None captures how photonic physics, coupled hardware choices, and complex AI workloads interact at scale.
\vspace{-5pt}

\section{\titlename: A Unified Physics-to-Workload Infrastructure}
\label{sec:Method}
\begin{figure}
    \centering
    \includegraphics[width=0.95\columnwidth]{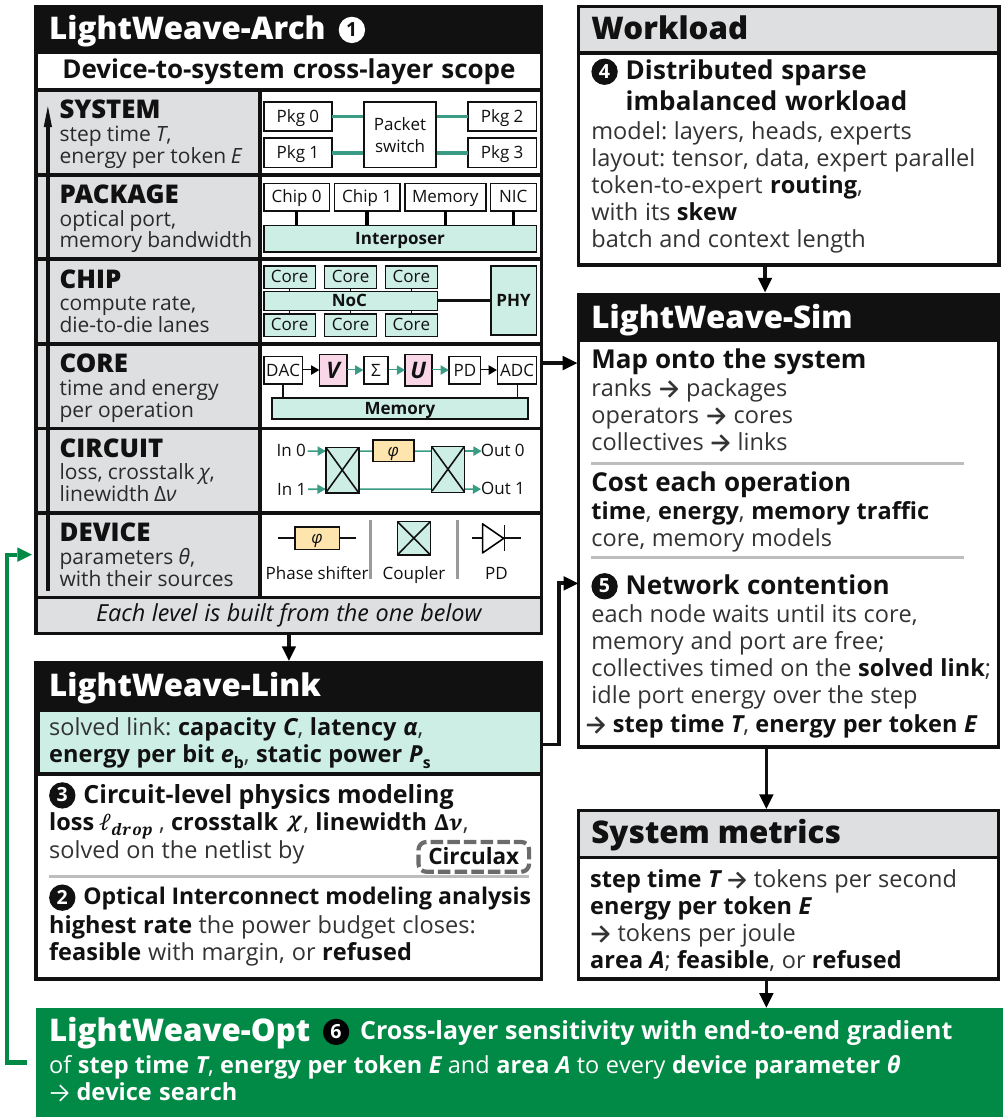}
    \caption{\small Overview of \titlename. Arch~\ding{202} describes the system from devices up; Link solves the circuit~\ding{204} with Circulax~\cite{daunt2026circulax} and performs the optical interconnect modeling analysis~\ding{203}; Sim maps the workload~\ding{205} and times it under network contention~\ding{206}; Opt propagates the end-to-end gradient~\ding{207} back to every device parameter (green path).}
    \label{fig:FrameworkOverview}
\end{figure}

Figure~\ref{fig:FrameworkOverview} summarizes \titlename, a unified modeling infrastructure connecting photonic devices, optical interconnects, system architecture, and distributed AI workloads.
\LWArch~constructs a \ul{hierarchical hardware representation} for \textbf{device-to-system modeling}~(\ding{202}), while \LWLink~translates \textbf{circuit-level physics}~(\ding{204}) into \ul{physics-derived optical interconnects} through \textbf{optical interconnect modeling and analysis}~(\ding{203}).
\LWSim~executes distributed AI workloads on the modeled hardware, capturing \textbf{workload imbalance}~(\ding{205}), \textbf{network contention}, and finite \textbf{resources}~(\ding{206}).
Beyond simulation, \LWOpt~propagates the \ul{end-to-end gradient} through the analytical models to expose \textbf{cross-layer sensitivity}~(\ding{207}) and support design exploration and \ul{technology pathfinding}.
This flow reveals how technology choices affect workload performance and efficiency, and which advances deliver system gains.

\subsection{\LWArch: Hierarchical EPIC AI System Modeling}
\label{sec:arch}
\LWArch~models the EPIC AI system of Fig.~\ref{fig:system} through a unified, parametric six-level hardware hierarchy (Fig.~\ref{fig:FrameworkOverview}).
Its \textbf{composable abstractions with cross-level interfaces} expose the physical quantities needed for system modeling: device parameters $\theta$; circuit loss, crosstalk $\chi$, and filter linewidth $\Delta\nu$; core latency and energy; chip throughput and die-to-die connectivity; and package optical ports and memory bandwidth.
These interfaces propagate hardware constraints across levels, e.g., electrical-lane reach and optical link feasibility.

\noindent\textbf{Network Fabric.}
The same description applies to the network: a transfer stays on chip, crosses the $n_d$ die-to-die lanes between two chips, or leaves the package over $n_h$ host lanes, the NIC, and the optical port to the fabric, whichever level its endpoints share (Fig.~\ref{fig:system}(a), (b)).
\textbf{The packaging form sets the host lanes}, i.e., their interface, carrier, and trace length, while their number $n_h$ follows from the port capacity $C$ that \LWLink solves.
\vspace{-5pt}

\subsection{\LWLink: Physics-Derived Optical Interconnects}
\label{sec:link}
\vspace{-2pt}
\LWLink~derives optical communication capabilities from device characteristics, circuit response, and link constraints.
Given the devices, $n_f$ fibers, $n_\lambda$ wavelengths, optional forward error correction (FEC), and packaging configuration, it determines the achievable link capacity and communication cost.
We illustrate the method using a microring-based wavelength-division-multiplexed (WDM) link, a representative optical I/O architecture~\cite{wade2020teraphy,rizzo2023kerr}.
\begin{figure}[t]
    \centering
    \includegraphics[width=\columnwidth]{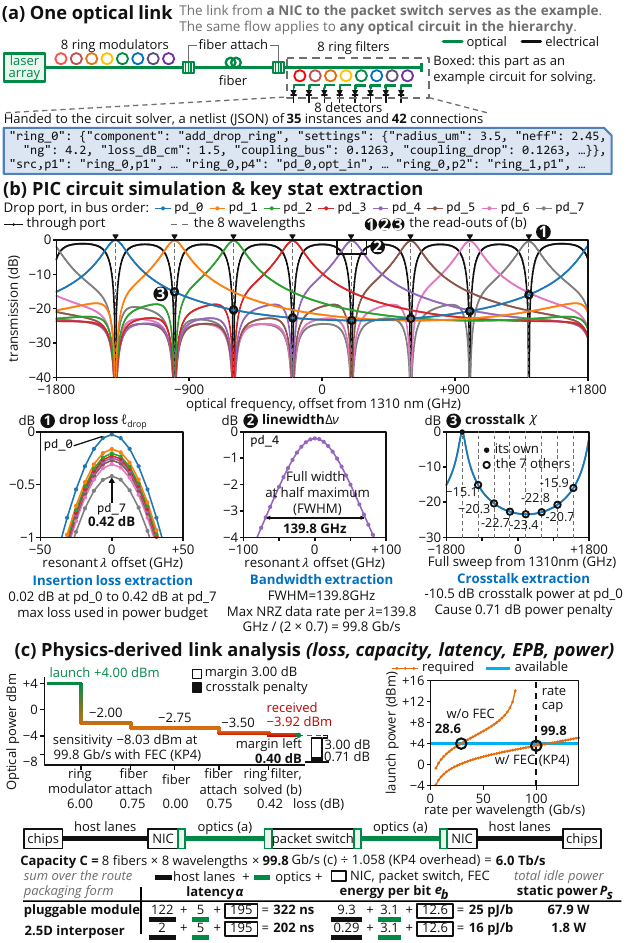}
    \caption{\small Physics-derived optical interconnect in \LWLink. Example: a NIC-to-switch link with 200G-class microring devices, 8 wavelengths per fiber, NRZ signaling, and KP4~\cite{ieee8023kp4} as the chosen FEC code. (a)~The link and the netlist of its receive filter bank, solved with Circulax~\cite{daunt2026circulax}. (b)~Solved spectra and the extracted drop loss $\ell_{\mathrm{drop}}$, linewidth $\Delta\nu$, and crosstalk $\chi$. (c)~Power budget at the solved rate, and the solved link over its route for two packaging forms.}
    \label{fig:link_demo}
    \vspace{-10pt}
\end{figure}

\noindent\textbf{Circuit-Level Physics.}
\LWLink~constructs photonic circuit netlists from parameterized device libraries and interfaces with circuit solvers such as Circulax~\cite{daunt2026circulax}.
For the cascaded ring-filter receiver in Fig.~\ref{fig:link_demo}(a), the solver computes the power transmission $T_k(f)$ at detector $k$, from which we extract worst-case drop loss $\ell_{\mathrm{drop}}$, filter linewidth $\Delta\nu$, and inter-channel crosstalk $\chi=\max_k\sum_{j\neq k}T_k(f_j)/T_k(f_k)$.
These circuit-level characteristics capture accumulated loss and spectral interference that isolated device specifications cannot resolve.

\noindent\textbf{Optical Interconnect Modeling.}
\LWLink~derives the \textbf{physically achievable operating point} under optical power, noise, bandwidth, and forward error correction (FEC) constraints.
At wavelength rate $R$, receiver sensitivity $S(R;\chi)$ sets the minimum received power for target bit-error rate (uncoded or FEC threshold), accounting for shot, amplifier, and relative-intensity noise over $0.7R$ bandwidth and crosstalk-induced eye closure.
The maximum feasible rate is
\begin{equation}
    \small
    R^\star\!=\max\Bigl\{R:\!P_{\mathrm{tx}}\!-\!\sum\nolimits_k\!\ell_k-m\ge S(R;\chi),\!0.7R\le\min\bigl(\tfrac{\Delta\nu}{2},f_d\bigr)\Bigr\},
    \label{eq:rate}
\end{equation}
where $P_{\mathrm{tx}}$ is the per-wavelength launch power, $\ell_k$ includes path and drop losses $\ell_{\mathrm{drop}}$, $m$ is the margin, and $f_d$ is the minimum modulator/detector bandwidth.
The resulting \textbf{physics-derived link abstraction} specifies capacity, latency, energy/bit, and static power:
\begin{equation}
    \small
    C=\frac{n_f n_\lambda R^\star}{1+\rho},~\alpha=\sum_j\tau_j,~ e_b=\sum_j e_j,~
    P_s=P_h+P_{\mathrm{cw}}+P_{\mathrm{ring}},
    \label{eq:wire}
\end{equation}
where $\rho$ is the FEC overhead, and $\alpha$ and $e_b$ aggregate communication-path latency and energy, including FEC decoding.
Crucially, static power $P_s$ persists during idle periods, comprising host-lane power $P_h$, laser power $P_{\mathrm{cw}}$ sized by the optical budget, and ring tuning power $P_{\mathrm{ring}}$.
Packaging choices further affect $\alpha$, $e_b$, and $P_h$ through their host-lane configurations.
Thus, achievable communication capacity and energy cost emerge from coupled physical and architectural choices, directly linking photonic technology constraints to system-level performance and efficiency.

\noindent\textbf{Case Study: From Circuit Physics to System-Level Link Capability.}
Figure~\ref{fig:link_demo} shows how \LWLink~translates circuit-level physics into realizable communication capability and cost, using a NIC-to-switch link with 200G-class microring devices, 8 wavelengths per fiber, and KP4~\cite{ieee8023kp4} FEC (input threshold $2.4\times10^{-4}$, $\rho=5.8\%$).
In Fig.~\ref{fig:link_demo}(a)(b), circuit simulation of the 35-instance, 42-connection receive filter bank reveals accumulated drop loss (0.02-0.42 dB), a 139.8 GHz linewidth, and $-10.5$ dB crosstalk that incurs a 0.71 dB power penalty.
These characteristics directly determine the achievable operating point in Fig.~\ref{fig:link_demo}(c): with $+4$ dBm launch power and $-3.92$ dBm received, the uncoded link is power-limited to 28.6 Gb/s at a $10^{-12}$ error target, while KP4 shifts the bottleneck to filter bandwidth and enables 99.8 Gb/s with 0.40 dB to spare beyond the 3 dB margin.
This \textbf{3.3$\times$ net capacity gain (after the KP4 overhead) reveals a physics-dependent FEC tradeoff} that fixed-bandwidth abstractions cannot capture.
At the system level, the resulting 6.0 Tb/s port incurs 322 ns latency, 25 pJ/b, and 67.9 W static power with pluggable optics, versus 202 ns, 16 pJ/b, and 1.8 W with a 2.5D interposer.
Thus, \textbf{identical optical capacity can carry different system costs}, showing why circuit physics and packaging must be modeled jointly.

\subsection{Workload Generation and Contention-Aware Execution}
\label{sec:sim}
\begin{figure}[t]
    \centering
    \includegraphics[width=\columnwidth]{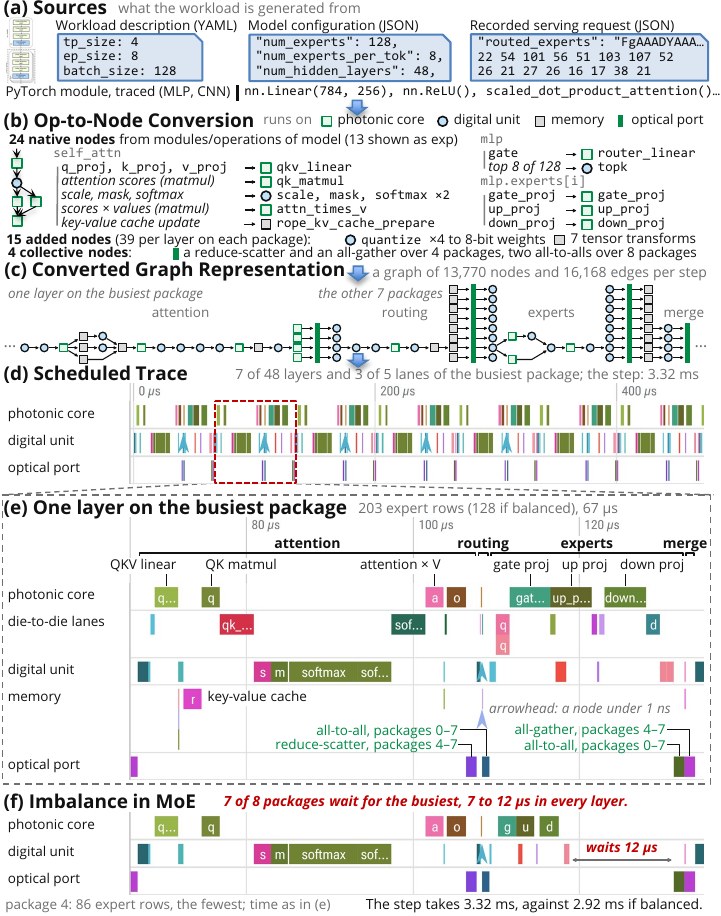}
    \caption{\small Workload generation and scheduling in \LWSim. Example: one decode step of Qwen3-30B-A3B~\cite{yang2025qwen3} on 8 packages of the published design (TP groups of 4, experts over all 8, 16 sequences per package), with the expert routing recorded from a served request~\cite{zheng2024sglang}. (a)-(c)~Inputs, conversion into hardware-bound nodes, and the generated graph. (d),\,(e)~Scheduled trace of the busiest package. (f)~Imbalanced routing: the busiest package receives 203 expert rows (128 if balanced), and the step takes 3.32 instead of 2.92\,ms.}
    \label{fig:workload_demo}
    \vspace{-10pt}
\end{figure}

\LWSim~enables \textbf{execution-independent workload modeling} by constructing distributed AI workloads directly from model specifications and parallelization strategies, without requiring execution traces or access to large-scale hardware clusters.
This capability is particularly critical for exploring emerging EPIC architectures that have not yet been physically realized.

\noindent\textbf{Workload Generation.}
Given a model configuration (layers, heads, $E$ experts, $k$ per token) or a traced PyTorch module, \LWSim~constructs a hardware-mapped execution graph under a specified parallelization strategy (TP, DP, EP) and workload configuration ($b$ sequences per package, context length).
Model operations are mapped to corresponding hardware: matrix products to photonic cores, element-wise/nonlinear operators to digital units, and cache or tensor transfers to memory.
The generator also inserts hardware-dependent operations absent from the original model, including quantization, tensor transformations, and distributed collectives: a reduce-scatter and an all-gather per TP group and two all-to-alls for EP expert dispatch and return.

For \textbf{dynamic workloads} such as mixture-of-experts (MoE) LLMs, \LWSim~captures expert-routing imbalance through recorded~\cite{zheng2024sglang} or specified distributions.
Given the fraction $\pi_p$ of the $bNk$ routed expert rows assigned to package $p$, obtained from a serving engine~\cite{zheng2024sglang} or specified analytically ($1/N$ for balanced routing), the workload assigns $r_p=\lceil bNk \pi_p\rceil$ expert rows to package $p$.
The hardware-mapped execution graph captures operators, tensor shapes, computation costs, and dependencies for contention-aware scheduling.

\noindent\textbf{Contention-Aware Execution.}
\LWSim~uses an event-driven, resource-aware scheduler to capture computation, communication, and synchronization across distributed packages.
Each operation $v$ starts only when its predecessors have completed and its required hardware resources $\mathrm{res}(v)$ are available:
\begin{equation}
    s_v=\max\bigl\{\max_{u\to v}(s_u+d_u+\delta_{uv}),\;\max_{q\in\mathrm{res}(v)}F_q\bigr\},
    \label{eq:start}
\end{equation}
where $d_v$ is the operation duration, $\delta_{uv}$ is the transfer delay from predecessor $u$, and $F_q$ is the release time of resource $q$.
Operation costs are derived from the underlying hardware: matrix products are tiled and costed cycle by cycle on photonic cores~\cite{yin2025simphony}, digital operations follow the vector-unit throughput, memory bandwidth constrains execution, and distributed collectives use the physics-derived link $(C,\alpha)$.
Collectives synchronize participating packages and exclusively occupy their optical ports, exposing \textbf{network contention and workload imbalance} as delays propagate across packages.
The inference step time $T$ is determined by the completion of the last scheduled operation.

\noindent\textbf{Workload-Coupled Energy Modeling.}
\LWSim~couples physics-derived optical power with distributed workload scheduling to capture both activity-dependent and time-dependent energy costs.
Beyond computation, memory, and data-transfer energy, a port carrying data for $t_a$ and powered for $T_{\mathrm{on}}$ incurs idle energy per token:
\begin{equation}
e_{\mathrm{idle}}=\frac{(P_h+P_{\mathrm{cw}}) (T_{\mathrm{on}}-t_a)+P_{\mathrm{ring}} T}{b},
\label{eq:idle}
\end{equation}
where $T_{\mathrm{on}}=T$ for always-on operation, or the collective duration plus wake-up overhead under power gating.
\textbf{Workload-aware scheduling captures the impact of system-wide execution on optical energy efficiency}, beyond conventional models that estimate communication energy solely from total transferred bits and a fixed energy per bit (EPB).~\cite{ding2025photonicfabric,bernadskiy2025moe3d}

\noindent\textbf{Case Study: From Dynamic Workloads to System-Level Bottlenecks.}
Figure~\ref{fig:workload_demo} demonstrates how \LWSim~captures heterogeneous execution, resource contention, and workload imbalance in one decode step of Qwen3-30B-A3B~\cite{yang2025qwen3} ($E=128$, $k=8$, 48 layers) across eight packages, with TP groups of 4, 16 sequences per package, and recorded expert routing.
In (a)-(c), the model and distributed execution requirements generate a hardware-mapped graph of 13,770 nodes and 16,168 edges; on each package, a layer has 24 nodes from the model and 15 added ones, four of them collectives shared with other packages.
The execution trace in (d),\,(e) reveals fragmented photonic-core utilization due to interleaved digital computation, die-to-die transfers, and four optical collectives per layer.
More critically, (f) exposes how input-dependent expert routing creates system-wide synchronization penalties: package loads range from 86 to 203 expert rows (128 if balanced), forcing 7/8 packages to wait 7-12\,$\mu$s per layer.
This imbalance increases step time from 2.92 to 3.32\,ms, a \textbf{13.7\% slowdown} that idealized balanced-workload models would miss.

\subsection{End-to-End Gradient for Cross-Layer Sensitivity}
\label{sec:opt}
\LWOpt extends physics-to-workload simulation into \textbf{system-guided technology exploration}, enabling bottleneck diagnosis, cross-layer sensitivity analysis, and hardware co-design.
Built on differentiable tensor models, the same engine supports forward system evaluation and backward sensitivity propagation (green path of Fig.~\ref{fig:FrameworkOverview}).
For each system metric $y$, including step time $T$, energy per token $E$, and core area, a single reverse pass computes the elasticity $\varepsilon_{y,\theta}=\partial\ln y/\partial\ln\theta$ with respect to device parameters $\theta$, avoiding finite differences~\cite{reddi2026mlsysim} and learned surrogates~\cite{bai2026chiplight}.
Solved quantities such as $R^\star$ admit implicit differentiation, while gradients through scheduling maxima follow the active critical path; integer counts and circuit solver outputs remain fixed.
These local sensitivities identify performance-critical hardware parameters and rank technology families by their system-level impact.
Beyond sensitivity analysis, \LWOpt supports \textbf{mixed discrete--continuous design exploration}, combining gradient-based optimization of continuous hardware parameters with discrete search over device selections, packaging, and architectural configurations.
The framework also provides a foundation for extending gradient-based exploration to discrete design choices through continuous relaxations or gradient estimators such as straight-through estimation (STE).
This enables \textbf{system-guided technology pathfinding and cross-layer co-design}, translating workload-level objectives into actionable hardware and architectural improvements.

\section{Evaluation}
\label{sec:eval}

\subsection{Evaluation Setup}
\label{sec:setup}
Unless stated otherwise, we evaluate $N=256$ packages connected through a single tier of packet switching~\cite{broadcom2025tomahawk6}.
Each package (Fig.~\ref{fig:system}) holds the published LT-B design of the Lightening-Transformer~\cite{NP_HPCA2024_Zhu}, i.e., 8 photonic cores of size 12$\times$12 with 12 wavelengths at 5\,GHz; a 512-wide FP8 digital vector unit at 1\,GHz~\cite{agrawal2021ai7nm}; HBM at 16\,TB/s; 128 die-to-die lanes of 32\,Gb/s~\cite{ucie2024spec}; and an always-on pluggable optical port of 8 fibers $\times$ 8 wavelengths, solved by \LWLink{} at 99.8\,Gb/s with KP4 (6.0\,Tb/s).
This setting is noted as \emph{published design} and is used as the baseline.
Five workloads run with 16 sequences per package: decode steps at a 2,048-token context of Qwen3-30B-A3B~\cite{yang2025qwen3} (workload~A), DeepSeek-V3~\cite{deepseek2024v3} (C), Llama-3.1-70B~\cite{grattafiori2024llama3} (D), and Mixtral-8x22B~\cite{jiang2024mixtral} (E), and the prefill of 512-token prompts on Qwen3-30B-A3B (B).
Attention is tensor-parallel in groups of four packages.
The experts form one expert-parallel group over all $N$ packages with a direct all-to-all exchange~\cite{deepseek2025deepep}: each package holds $\lceil E/N\rceil$ experts, so beyond $N=E$ (128 for workload~A) the expert set is replicated $N/E$ times, with routed tokens balanced over the replicas.
As the batch grows with $N$, every package computes the same number of expert rows at any scale and exchanges them with up to $N-1$ peers.

\subsection{Physics-to-System Model Validation}
\label{sec:validation}
\begin{figure}[t]
    \centering
    \includegraphics[width=\columnwidth]{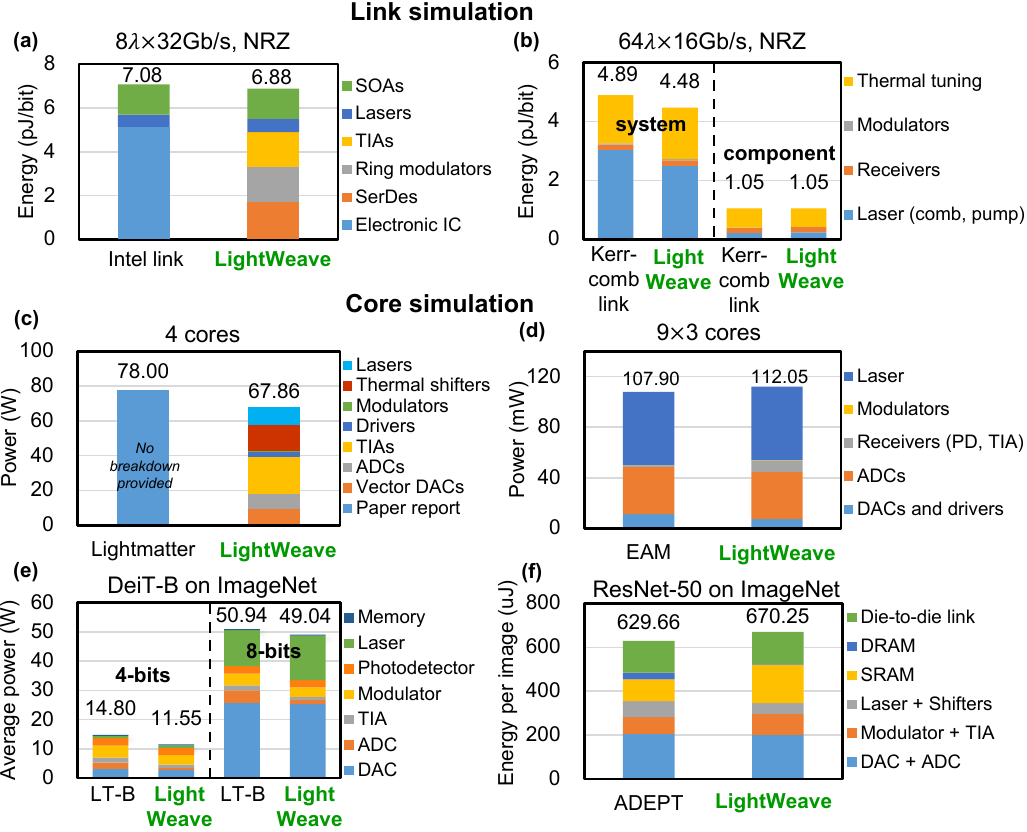}
    \caption{\small Validation against published data, with per-device breakdowns. Link level: energy per bit of (a)~the reported 8$\lambda\times$32\,Gb/s NRZ link of~\cite{huang2023intel8lambda} and (b)~the Kerr-comb-driven 64$\lambda\times$16\,Gb/s NRZ link of~\cite{rizzo2023kerr} (system and component device sets). Core level: (c)~power of the four-core photonic processor of~\cite{ahmed2025universal} (measured total); (d)~power of the 9$\times$3 electro-absorption modulator-based (EAM) tensor core of~\cite{dong2024partial}; (e)~average power of LT-B~\cite{NP_HPCA2024_Zhu} on DeiT-B~\cite{touvron2021deit}/ImageNet~\cite{deng2009imagenet} at 4 and 8 bits; (f)~energy per image of ADEPT~\cite{demirkiran2023adept} on ResNet-50~\cite{he2016resnet}/ImageNet.}
    \label{fig:validation}
\end{figure}

\begin{figure}[t]
    \centering
    \includegraphics[width=0.65\columnwidth]{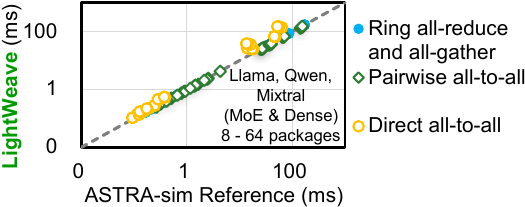}
    \caption{\small 
    Cross-check of \LWSim against ASTRA-sim~\cite{won2023astrasim2} using identical workload graphs and link parameters. Each point shows per-step communication time across 168 configurations (five MoE and three dense LLMs, prefill/decode, 8--64 packages), grouped by collective algorithm.
    ASTRA-sim uses a fully connected topology and \titlename one port per package to a switch, which explains the offset from the direct all-to-all.
}
    \label{fig:crosscheck}
    \vspace{-5pt}
\end{figure}

We establish \titlename's modeling credibility through \textbf{independent hardware validation and system-level cross-checks}, spanning optical links, photonic processors, and distributed communication.
As no complete distributed photonic LLM system has been experimentally characterized, we validate individual modeling levels against published hardware data and cross-check the system scheduler against an established simulator.

\noindent\textbf{Link and Core Levels.}
Using device parameters reported in the original studies, \LWLink{} reproduces the energy per bit of a reported 8$\lambda\times$32\,Gb/s link~\cite{huang2023intel8lambda} and a Kerr-comb-driven 64$\lambda\times$16\,Gb/s link~\cite{rizzo2023kerr} within 9\% (Fig.~\ref{fig:validation}).
Across four photonic processors~\cite{ahmed2025universal,dong2024partial,NP_HPCA2024_Zhu,demirkiran2023adept}, the median absolute relative error in power or energy is 6.4\%, with the largest deviation at 4-bit LT-B (-22\%), demonstrating consistency across diverse photonic computing technologies.

\noindent\textbf{System Level.}
As a cross-check of the scheduler, ASTRA-sim~\cite{won2023astrasim2} replays the same generated graphs on the same solved link for 168 configs (Fig.~\ref{fig:crosscheck}).
Where both tools model the same behavior, i.e., ring collectives and the pairwise all-to-all, the communication times agree within 3\%.
With the direct all-to-all, \titlename reports 1.08-2.87$\times$ longer times, because it queues all messages of a package at its single optical port, whereas the fully-connected topology of ASTRA-sim gives every pair of packages a dedicated link.

\subsection{Case Study 1: Cross-Layer System-Technology Co-Design}
\label{sec:codesign}
\begin{figure}[t]
    \centering
    \includegraphics[width=0.95\columnwidth]{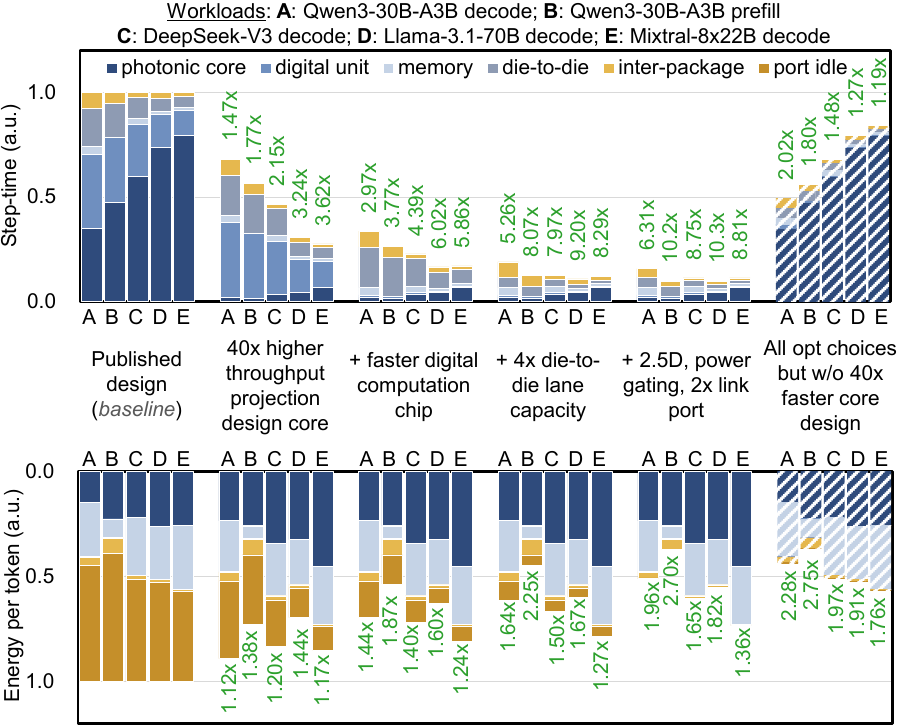}
    \caption{\small 
    Step-time (top) and energy-per-token (bottom) breakdowns for five LLM workloads on 256 packages, normalized to their baselines; green labels show throughput and efficiency gains. 
    \uline{Baseline}: LT-B~\cite{NP_HPCA2024_Zhu} with 8 cores/package, 0.5\,TFLOP/s digital compute, 128 die-to-die lanes~\cite{ucie2024spec}, and an always-on pluggable port (8 fibers $\times$ 8$\lambda\times$99.8\,Gb/s). 
    \uline{Cumulative upgrades}: 31$\times$ faster digital compute~\cite{agrawal2021ai7nm}, 512 die-to-die lanes, and a power-gated 2.5D optical port with 16 fibers; hatched bars exclude the faster photonic core.
    \uline{Workloads}: (A,B) Qwen3-30B-A3B~\cite{yang2025qwen3} decode/prefill; (C) DeepSeek-V3~\cite{deepseek2024v3}; (D) Llama-3.1-70B~\cite{grattafiori2024llama3}; (E) Mixtral-8x22B~\cite{jiang2024mixtral} decode (2,048-token context, 512-token prompts, 16 sequences/package).
}
    \label{fig:opt}
\end{figure}

Figure~\ref{fig:opt} reveals why isolated hardware improvements fail to translate proportionally into system gains, following a design path from the published design. 
Photonic cores account for only 35-79\% of step time, while always-on optical ports consume 43-61\% of energy per token despite transmitting for less than 8\% of each step.

\noindent\textbf{The Limits of Core-Only Scaling.}
A 40$\times$ faster photonic core delivers only 1.5--3.6$\times$ higher system throughput and 1.1--1.4$\times$ more tokens per joule, as bottlenecks shift to digital computation (44-55\% of step time) and die-to-die communication (19-33\%).

\noindent\textbf{Coordinated System-Technology Co-Design.}
\titlename{} tracks these shifting bottlenecks to guide complementary hardware improvements.
A 31$\times$ wider digital chip~\cite{agrawal2021ai7nm} exposes die-to-die bandwidth as the next bottleneck (39-71\% of step time); quadrupling the lanes shifts the limit to inter-package communication (up to 41\%); and a 2.5D co-packaged, power-gated port with twice the fibers reduces optical idle energy to below 1\% of token energy and shortens communication.
These coordinated choices achieve 6.3-10.3$\times$ higher throughput and 1.4-2.7$\times$ more tokens per joule.
Remarkably, the joint throughput gain exceeds the product of the core-alone and the rest-alone gains by 2.0-3.2$\times$, demonstrating \textbf{strong cross-layer synergy}.
Without the faster core, the other improvements yield only 1.2-2.0$\times$ higher throughput but the best energy efficiency (1.8-2.8$\times$), exposing a fundamental throughput-energy tradeoff.

\noindent\textbf{Integration Beyond 2.5D: Diminishing Returns.}
Replacing pluggable optics with 3D integration improves tokens per joule by 1.9--2.7$\times$ (workloads A-C), but 2.5D already captures over 99\% of this benefit.
The remaining static power is dominated by lasers, which tighter integration cannot eliminate, highlighting \textbf{2.5D integration as an energy-efficient sweet spot} that captures nearly all the benefits of tighter photonic integration.

\subsection{Case Study 2: Technology Pathfinding at 1,024 Packages}
\label{sec:pathfinding}
\begin{figure}[t]
    \centering
    \includegraphics[width=\columnwidth]{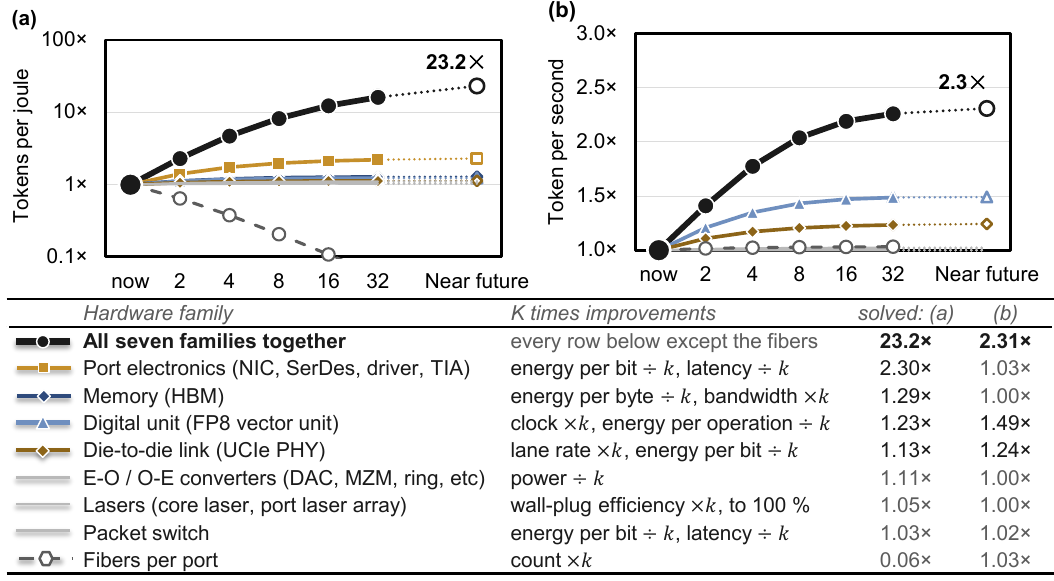}
    \caption{\small Technology pathfinding on the published design at 1,024 packages (workload~A of Fig.~\ref{fig:opt}): 
    gains in (a)~tokens/J and (b)~tokens/s from $k$-fold improvements in individual hardware families or all seven jointly.
The rightmost points show the limits of eliminating each family's cost; the table summarizes the improved parameters and limiting gains.
The baseline (`Now') achieves 46 tokens/J and 5.6 million tokens/s.
}
    \label{fig:future_projection}
    \vspace{-10pt}
\end{figure}

We demonstrate \titlename{} as a \emph{foundation for future photonic technology pathfinding} infrastructure by scaling the published design to 1,024 packages on workload~A, evaluating 1.75 million scheduled nodes per inference step in 25 minutes.
With step time varying by less than 0.1\% from 256 packages, the system achieves 5.6 million tokens/s and 46 tokens/J.

Figure~\ref{fig:future_projection} quantifies the system-level returns of improving each hardware family $k$-fold, revealing distinct technology priorities for throughput and energy efficiency.
For energy, port electronics offer the greatest leverage: a 2$\times$ improvement yields 1.4$\times$ more tokens/J, exceeding the ultimate gain from eliminating any other individual family's cost.
For throughput, digital computation and die-to-die connectivity offer the largest opportunities, with projected limits of 1.5$\times$ and 1.2$\times$, respectively.

Advancing all seven hardware families by 2$\times$ yields 2.3$\times$ higher energy efficiency and 1.4$\times$ higher throughput, with idealized limits reaching \textbf{23.2$\times$ tokens/J and 2.31$\times$ tokens/s}.
Technology priorities evolve with architectural progress: doubling optical fibers currently increases throughput by 1.6\% at a 36\% energy-efficiency penalty, while power gating reduces this penalty to 1\% and raises the throughput gain to 5\% in the co-designed system of Fig.~\ref{fig:opt}.

Even with idealized device improvements, 43\% of step time remains, primarily from photonic core execution; in the co-designed system, memory and communication account for 80\%.
These findings highlight \textbf{core parallelism, memory-system innovation, and optical interconnect co-design} as promising directions for continued system scaling.
Beyond these case studies, \titlename{} establishes a physics-grounded, workload-aware foundation for exploring emerging photonic technologies, investigating future scaling opportunities, and guiding coordinated system-technology research roadmaps.

\section{Conclusion}
\label{sec:conclusion}
We presented \titlename, a unified physics-to-workload infrastructure bridging photonic device/circuit physics, system architecture, and distributed AI workloads.
Through physics-derived hardware modeling, workload-aware simulation, and cross-layer sensitivity analysis, \titlename enables \textbf{system-level scaling analysis, bottleneck diagnosis, and technology pathfinding}.
Studies spanning up to 1,024 packages reveal how system bottlenecks constrain device-level gains, while coordinated compute, communication, and packaging advances unlock up to 10.3$\times$ higher throughput and expose new technology priorities.
\titlename establishes a \textbf{foundational infrastructure for physics-grounded system-technology co-design}, empowering future exploration of emerging photonic technologies and scalable, energy-efficient AI systems.



\end{document}